\documentclass[twocolumn]{article}
\usepackage{graphicx}
\usepackage{amsmath}
\usepackage{array}
\usepackage{multirow}
\usepackage{makecell}
\usepackage{authblk}
\usepackage[sorting=none,url=false]{biblatex}
\title{Self-gated free-running 3-D zero-echo-time cardiac MRI in mice}
\author[1,2]{Antti Aarnio}
\author[2,3]{Iida Räty}
\author[2,3]{Elias Ylä-Herttuala}
\author[1]{Mikko J. Nissi}

\affil[1]{Department of technical physics, University of Eastern Finland, Kuopio, Finland}
\affil[2]{A.I. Virtanen Institute for Molecular Sciences, University of Eastern Finland, Kuopio, Finland}
\affil[3]{Clinical radiology Unit, Imaging Center, Kuopio University Hospital, Finland}
\date{}

\begin{document}

\maketitle

\begin{abstract}
\noindent\textbf{Background:} 3-D cardiac MRI in mice often involves trade-offs between spatial resolution and acquisition time, requires careful acquisition planning, and may rely on invasive ECG needle electrodes. This study evaluated a free-running, self-gated, zero-echo-time approach for isotropic 3-D cardiac MRI in mice with minimal setup and planning and without external physiological gating.

\noindent\textbf{Methods:} Adult C57BL/6JOlaHsd mice (n = 12) were imaged at 9.4 T using Multi-Band-SWeep Imaging with Fourier Transform (MB-SWIFT), a surface coil, and a spiral phyllotaxis trajectory incorporating superior–inferior navigator spokes sampled at 42.4 Hz. Acquisition time was approximately 12 min 50 s, with a nominal isotropic resolution of 0.195 mm. Principal component analysis separated cardiac and respiratory motion signals for retrospective end-expiratory gating and reconstruction of 12 cardiac phases. Navigator-derived cardiac timing was compared with concurrently recorded electrocardiography (ECG) in eight mice with usable recordings. The effect of twofold retrospective acceleration with compressed sensing reconstruction was assessed by comparing left ventricular volumes and ejection fraction with full-data reconstructions.

\noindent\textbf{Results:}: Cardiac and respiratory motion were resolved in all mice without subject-specific sorting adjustments. Respiratory gating retained 68.5 ± 3.0\% of acquired data for cardiac reconstruction. Navigator-derived cardiac peak timing and cycle duration had root-mean-square errors of 3.86 and 2.52 ms, respectively, relative to ECG. Cycle-duration comparison yielded an R² of 0.97 and a regression slope of 0.97. However, the ECG reference was not fully independent because navigator information informed ECG processing. Mean end-diastolic volume, end-systolic volume, and ejection fraction were 49.4 ± 16.1 µL, 15.5 ± 7.4 µL, and 70.2 ± 6.6\%, respectively, for full-data reconstructions, versus 48.6 ± 16.0 µL, 15.6 ± 7.9 µL, and 69.6 ± 7.6\% for accelerated reconstructions.

\noindent\textbf{Conclusions:} The proposed method enabled isotropic, self-gated, free-running 3-D cardiac MRI in healthy mice, with navigator-derived cardiac timing closely matching the partially dependent ECG reference. Retrospective acceleration produced similar left ventricular measurements, supporting further evaluation of shorter acquisitions
\end{abstract}

\section{Introduction}
Magnetic resonance imaging (MRI) plays a key role in assessing cardiac function, morphology, and tissue properties \cite{vonKnobelsdorff-Brenkenhoff2023, russo2020_CardiacMRItechnical, busse2020_CardiacMRIUpdate}. In humans, free-running, self-gated, radial 3-D cardiac MRI has been demonstrated on clinical scanners \cite{disopra2019_automatedapproachfully, pang2014_ECGnavigatorfreefourdimensional} and addresses several limitations of conventional cardiac MRI, including acquisition inefficiency, complex view planning, and the need for breath-holds and external gating devices. These methods acquire data continuously, derive physiological motion signals from repeatedly sampled k-space navigators, and retrospectively reconstruct images at different cardiac and respiratory phases. The isotropic image resolution also allows retrospective reformatting into arbitrary planes, facilitating flexible analysis.

In contrast, cardiac MRI in mice commonly relies either on external physiological gating, using electrocardiography (ECG) for cardiac gating and pneumatic sensors for respiratory gating, or on pseudo-3-D (i.e., 2-D multislice) self-gated acquisitions \cite{lindsey2018_Guidelinesmeasuringcardiac, Schneider2018,Ruff2000}. External gating requires additional hardware and setup, may involve invasive animal preparation, and, together with view planning, consumes anesthesia time before imaging even begins. Moreover, gradient-induced interference and magnetohydrodynamic effects can distort ECG signals and complicate reliable triggering, particularly at the high field strengths, which are commonly used in mouse studies \cite{fischer1999_NovelrealtimeRwave, disopra2019_automatedapproachfully}. Existing free-running, self-gated pseudo-3-D approaches for mice avoid the need for external gating but commonly compromise on anatomical coverage, through-plane resolution, or acquisition time \cite{nieman2009_ThreedimensionalvivoMRIa, motaal2015_Functionalimagingmurine, hoerr2013_Cardiacrespiratoryselfgatedcine, feintuch2007_4DcardiacMRI}.

Free-running, self-gated, 3-D imaging in mice could provide benefits similar to those demonstrated in humans while allowing a greater proportion of the available anesthesia time to be devoted to imaging. Three-dimensional heart coverage with isotropic resolution could also facilitate accurate anatomical and functional assessment of all four cardiac chambers from a single scan, supporting a more comprehensive analysis of cardiac function and disease \cite{lim2006_Increasedleftatrial,nierop2013_PhenotypingLeftRight,linna-kuosmanen2024_Transcriptomicspatialdissection,hanif2017_Leftatrialremodeling,badano2024_conundrumreferencevalues,leung2008_Echocardiographicevaluationleft, gunasekaran2026_rightventriclefocus}. Additionally, small-animal models allow the study of cardiovascular disease models in a controlled setting and for the imaging findings, for example ventricular mass and ejection fraction, to be compared with complementary measurements, such as histology, to help relate these findings to underlying tissue characteristics and disease processes \cite{raty2025_Exvivoimaging, Schneider2018, MouseHandbook, feintuch2007_4DcardiacMRI}.

A major challenge for cardiac MRI of mice is the high heart rate, which can reach approximately 600 beats per minute (10 Hz) under anesthesia \cite{johnson2008_IntroductionRodentCardiac, chaves2001_Noninvasiveechocardiographicstudies, li2020_TechnicalAspectsvivo}. Going strictly by the Nyquist criterion, such motion in a band-limited signal requires a sampling frequency above 20 Hz. However, physiological signals are not strictly band-limited and contain higher harmonics and noise. Reliable motion extraction may thus require substantially higher navigator sampling rates \cite{pang2014_ECGnavigatorfreefourdimensional}. Short repetition times and an acquisition scheme that permits frequent navigator sampling are therefore important for resolving rapid cardiac motion in mice.

Zero-echo-time imaging can fulfill both requirements. In these inherently 3-D radial steady-state sequences, the imaging gradients remain on throughout, and the free induction decay signal is acquired shortly after excitation, yielding an essentially zero echo time and minimal repetition time \cite{hafner1994_Fastimagingliquids, madio1995_Ultrafastimagingusing, weiger2012_MRIZeroEcho, idiyatullin2015_MultiBandSWIFT}. Because each radial readout samples values close to the k-space center, it is sensitive to motion, whereas the whole acquisition remains relatively robust to motion artifacts due to the inherent averaging of these central k-space values. Nevertheless, because the exact k-space center is missed due to the dead-time gap and cannot be used for motion extraction, as is possible, for example, with gradient recalled echo \cite{larson2004_Selfgatedcardiaccine, disopra2019_automatedapproachfully}, a repeatedly acquired navigator spoke along a fixed direction is needed for motion self-gating. The fixed direction navigator approach in combination with a principal component analysis (PCA) has been shown to be better than the center of k-space approach in humans \cite{disopra2019_automatedapproachfully}. A spiral phyllotaxis trajectory allows such a navigator to be flexibly incorporated at the chosen sampling frequency while, due to the golden-angle nature of the acquisition, maintaining adequate k-space coverage for each motion-resolved image \cite{piccini2011_Spiralphyllotaxisnatural, ljungberg2022_Motioncorrectedsilent}.

Retrospectively resolving multiple motion states at high spatial and temporal resolution within practical scan times typically requires reconstruction from undersampled data. While radial MRI tolerates undersampling relatively well, severe undersampling still reduces image detail and increases noise and artifacts. Compressed sensing (CS) \cite{donoho2006_Compressedsensing, candes2006_NearOptimalSignalRecovery, candes2006_Robustuncertaintyprinciples} has been widely used to address this problem \cite{lustig2007_SparseMRIapplication}; it combines sufficiently incoherent undersampling with sparsity-promoting reconstruction to suppress noise and undersampling artifacts.

Inspired by the approach presented in \cite{disopra2019_automatedapproachfully}, in this study we propose and evaluate a free-running, self-gated, isotropic 3-D cardiac MRI method for mice. It combines the Multi-Band-SWeep Imaging With Fourier Transform (MB-SWIFT) \cite{idiyatullin2015_MultiBandSWIFT}, a zero-echo-time imaging sequence, with retrospective motion sorting based on principal component analysis. A spiral phyllotaxis trajectory is used to interleave a cyclically repeated superior–inferior navigator spoke into the continuous acquisition, and concurrent ECG recordings provide a reference for evaluating the accuracy of the navigator-derived cardiac motion signal. We also assess how retrospective acceleration, i.e., retrospective undersampling to approximate shorter acquisitions, combined with CS reconstruction using spatiotemporal total-variation regularization, affects the heart functional parameter estimation. We show that the cardiac motion signal derived from the navigator magnitude agrees closely with the ECG, respiratory motion can be extracted from the same navigator data for respiratory gating, and CS can be used to accelerate the acquisition without affecting the estimated left ventricular functional parameters.

\section{Methods}
The motion extraction with PCA and ECG processing were implemented in MATLAB R2024b (MathWorks Inc., Natick, CA, USA). ECG data was processed with the help of EEGLAB \cite{delorme2004_EEGLABopensource}. The image reconstruction was implemented in Python with JAX \cite{jax2018github, barnett2019_ParallelNonuniformFast, shih2021_cuFINUFFTloadbalancedGPU}.

\subsection{Animals and imaging}
Animal experiments were approved by the National Experimental Animal Board of Finland and performed following the ARRIVE guidelines and guidelines of the Finnish Act on Animal Experimentation and Directive 2010/63/EU of the European Parliament under the license ESAVI-2024-011569. 

Male (n = 6; age, 14 weeks; weight, 30--32 g) and female (n = 6; age, 14 weeks; weight, 23--26 g) C57BL/6JOlaHsd mice (Animal Centre of the University of Eastern Finland) were imaged on a 9.4 T scanner running OpenVnmrJ (Varian Associates Inc., Palo Alto, CA, USA) with a 15-mm transmit/receive radiofrequency surface coil (Neos Biotec, Pamplona, Spain).

During imaging, the mice were anesthetized with isoflurane (5\% induction, 1.5\%--2\% maintenance). Body temperature was maintained at approximately 37\,$^\circ$C using warm-water circulation tubes and a blanket. Respiration was monitored with a pneumatic respiratory pillow and maintained at 40--80 breaths per minute by adjusting the isoflurane concentration. A four-lead subcutaneous needle electrode ECG was recorded synchronously with the sequence timing using a Bittium NeurOne system (Bittium Corporation, Oulu, Finland).

Images were acquired with the MB-SWIFT sequence using a spiral phyllotaxis trajectory \cite{ljungberg2022_Motioncorrectedsilent} consisting of 2584 interleaves of 23 spokes each, the first spoke of each interleave being a superior--inferior navigator. The imaging parameters were: repetition time, 1.0256 ms; field of view, 25 mm$^3$; matrix size, $128^3$; nominal resolution, 0.195 mm isotropic; receiver bandwidth, 384 kHz; flip angle, 4$^\circ$; number of gaps, 2; and twofold readout oversampling. The resulting navigator sampling frequency was 42.4 Hz. To enable estimation of a gradient artifact template for ECG processing (Section~\ref{sec:ecg_processing}), the trajectory was divided into ten segments and each segment was acquired with ten consecutive repeats before proceeding to the next, instead of repeating the entire trajectory sequentially. The first nine segments had 258 interleaves and the last segment had 262 interleaves. Because of hardware limitations, the data were saved after the ten repetitions of each segment, resulting in ten acquisition partitions, separated by a delay of approximately 4 s to allow for saving and clearing data buffer. The total acquisition time was approximately 12 min 50 s including the delays between partitions.

\subsection{Motion extraction} \label{sec:motion}
For each acquisition partition, the navigator spokes were extracted and Fourier transformed into projections. The magnitude projections from all partitions were concatenated into a single matrix, and PCA was performed via singular value decomposition. The temporal principal components were then split back into the ten acquisition partitions to prevent the discontinuities between the partitions from affecting the subsequent spectral analysis.

For each partition, the cardiac and respiratory components were selected as the temporal principal component with the highest power spectral peak in the 6--12 Hz and 0.2--2.5 Hz range, respectively. If different components were selected for different partitions, the most frequently selected component was used for all partitions to ensure that the same motion was tracked. The selected respiratory and cardiac components were low-pass and band-pass zero-phase filtered, respectively, with fourth order Butterworth filters. The low-pass cut-off frequency was set to five times the respiratory frequency or 1 Hz below the cardiac frequency, whichever was lower, and the band-pass cut-offs were set to $\pm1$ Hz around the cardiac frequency.

Peaks in the filtered respiratory and cardiac signals were detected with minimum peak distances of 0.5 and 0.66 times the respective motion period, estimated from the dominant spectral peak of each signal. For the respiratory signal, peaks were additionally required to exceed 0.4 times the maximum detected peak height. The location of each detected peak was iteratively refined with a non-linear fractional peak estimation method~\cite{prager2020_WirelessSubnanosecondRF}. Peak-to-peak intervals were calculated, and a peak was deemed valid, if the following interval was between 1.5 and 0.5 times the 20 peaks long moving median peak-to-peak interval estimate.

Because principal components are unique only up to sign, the detected cardiac peaks could correspond to either end-diastole or end-systole, assuming that the cardiac component tracks ventricular volume changes (see Section~\ref{sec:results}). For each mouse with usable ECG, both the cardiac component and its sign-inverted counterpart were subjected to peak detection. A navigator-derived peak was considered matched to an ECG-derived R-peak if their absolute time difference was less than 0.1 times the median navigator-derived peak-to-peak interval. The sign-inverted counterpart was used if it yielded more matched peaks than the original.

Only data acquired during the quiescent end-expiratory phase were used for cardiac binning. This phase was defined as respiratory signal values within one median absolute deviation of the signal median. Each cardiac cycle (peak-to-peak interval) was divided into 12 equal-duration bins, and data from corresponding bins across cycles were combined into a single k-space dataset for each cardiac phase. Because of limitations in the reconstruction framework, all bins were truncated to the same number of readouts, equal to the smallest bin count, by discarding the last acquired readouts where necessary (Table~\ref{table: params}).

\subsection{ECG processing} \label{sec:ecg_processing}
The ECG was sampled at 80 kHz. To remove scanner-induced artifacts, the signal was first zero-phase low-pass filtered with a Butterworth filter (order 4, cut-off 300 Hz). A gradient artifact template was then estimated from the ten repetitions of each segment and subtracted from the signal. Because the repetitions of each segment were acquired close together in time, the template was largely unaffected by possible gradient drift. The signal was then decimated to 2500 Hz sampling frequency and zero-phase high-pass filtered with a Butterworth filter (order 4, cut-off 20 Hz). Following visual inspection, ECG data from eight of the twelve mice were considered sufficiently reliable for R-peak detection.

Low ECG signal quality check and R-peak detection were performed after squaring and moving-sum filtering the processed ECG signal. The ECG signal was deemed low quality and discarded if a smoothed moving mean estimate over a 6 R-peak wide centered window was elevated three times above the 5 percentile lows of the whole acquisition. R-peaks were detected from the quality-checked signal with the minimum distance between consecutive peaks set to 0.75 times the navigator-estimated cardiac period. Peak locations were refined after detection identically as with Section~\ref{sec:motion}. To reduce false detections caused by residual noise and artifacts, R-peaks were accepted only if they matched a navigator-derived peak according to the criterion defined in Section~\ref{sec:motion}. Peak-to-peak intervals were calculated as in Section~\ref{sec:motion} but with 150 peaks long moving median. 

Because the ECG analysis uses information shared between the navigator and ECG signals, the ECG reference was not fully independent of the navigator signal. The proportion of excluded R-peaks is therefore reported (Table~\ref{table: params}). 

\subsection{Comparison with ECG} \label{sec:ecgcomp} 
Agreement between navigator- and ECG-derived cardiac motion was assessed with a peak location, $e^\text{t}$, and cycle length, $e^\text{c}$, error defined as
\begin{equation}
e^\text{t}_n = N_n - E_n,
\end{equation}
where $n=1,\cdots,N$ indexes the matched peaks, $N$ is the number of matched peaks, and $E_n$, $N_n$ are the timestamps of the matched ECG and navigator-derived peaks, respectively, and
\begin{equation}
    e^\text{c}_n = (N_{n+1} - N_{n}) - (E_{n+1} - E_{n}).
\end{equation}
Both errors were only calculated for the valid peaks and the corresponding intervals.

\subsection{Image reconstruction} \label{sec:image_recon}
Before reconstruction, the k-space trajectory was rotated by 45$^\circ$ about the y-axis to approximately align the long axis of the heart with one of the principal planes of the image matrix. The same rotation was applied to all mice. The binned, rotated data were reconstructed with four iterations of the preconditioned~\cite{ong2020_AcceleratingNonCartesianMRI} LSMR algorithm~\cite{fong2011_LSMRIterativeAlgorithm}, which solves
\begin{equation}
    \hat{x}=\arg\min_x \|Ax-y\|_P^2,
\end{equation}
where $\hat{x}$ is the estimated image series, $A$ is the block-diagonal non-uniform fast Fourier transform operator, $y$ is the binned k-space data, and $P$ is the block-diagonal preconditioner. The low number of iterations acts as implicit regularization through early stopping.

To assess retrospective twofold acceleration, i.e. a 6 minute acquisition, the motion extraction was repeated for only the first five of the ten acquired partitions, the data were rotated, as with the LSMR reconstruction, and reconstructed by solving the spatiotemporal total-variation-regularized problem
\begin{equation}
    \hat{x}=\arg\min_x \|Ax-y\|_P^2 + \alpha_s\|\nabla_s x\|_{2,1} + \alpha_t\|\nabla_t x\|_1,
\end{equation}
where $\nabla_s$ and $\nabla_t$ denote first-order finite differences in the spatial and temporal dimensions, respectively, and $\alpha_s$ and $\alpha_t$ are regularization parameters manually tuned to balance noise suppression against excessive blurring. Regularization parameters were the same for all mice. The problem was solved with the alternating direction method of multipliers (ADMM) \cite{boyd2011_DistributedOptimizationStatistical}, with automatic adaptation of the penalty parameter \cite{wohlberg}, using 50 outer and 5 inner iterations. The preconditioned LSMR was used for the inner least-squares subproblem. 

For mice without usable ECG, the sign of the cardiac signal was not resolved. For visualization, image series from the mice that began at end-systole, identified visually, were therefore circularly shifted by six cardiac phases so that all series began approximately at end-diastole.

\subsection{Left ventricular function}
Left ventricular end-diastolic (EDV), and -systolic (ESV) volumes were manually segmented from the full-data and retrospectively accelerated image series to compare how the acceleration affects the functional analysis. All full data segmentations were performed first, followed by the accelerated ones. Ventricular regions of interest were drawn from the apex of the heart to the ventricle-atria borderline. The same expert performed all segmentations. For volume estimation, voxel volume 0.0075 µL was used. Ejection fraction (EF) was calculated from the ventricular volumes.

\subsection{Data availability}
All data and the motion extraction codes are available at (will be made available at the time of publishing).

\section{Results} \label{sec:results}
\begin{figure*}
    \centering
    \includegraphics[width=1\linewidth]{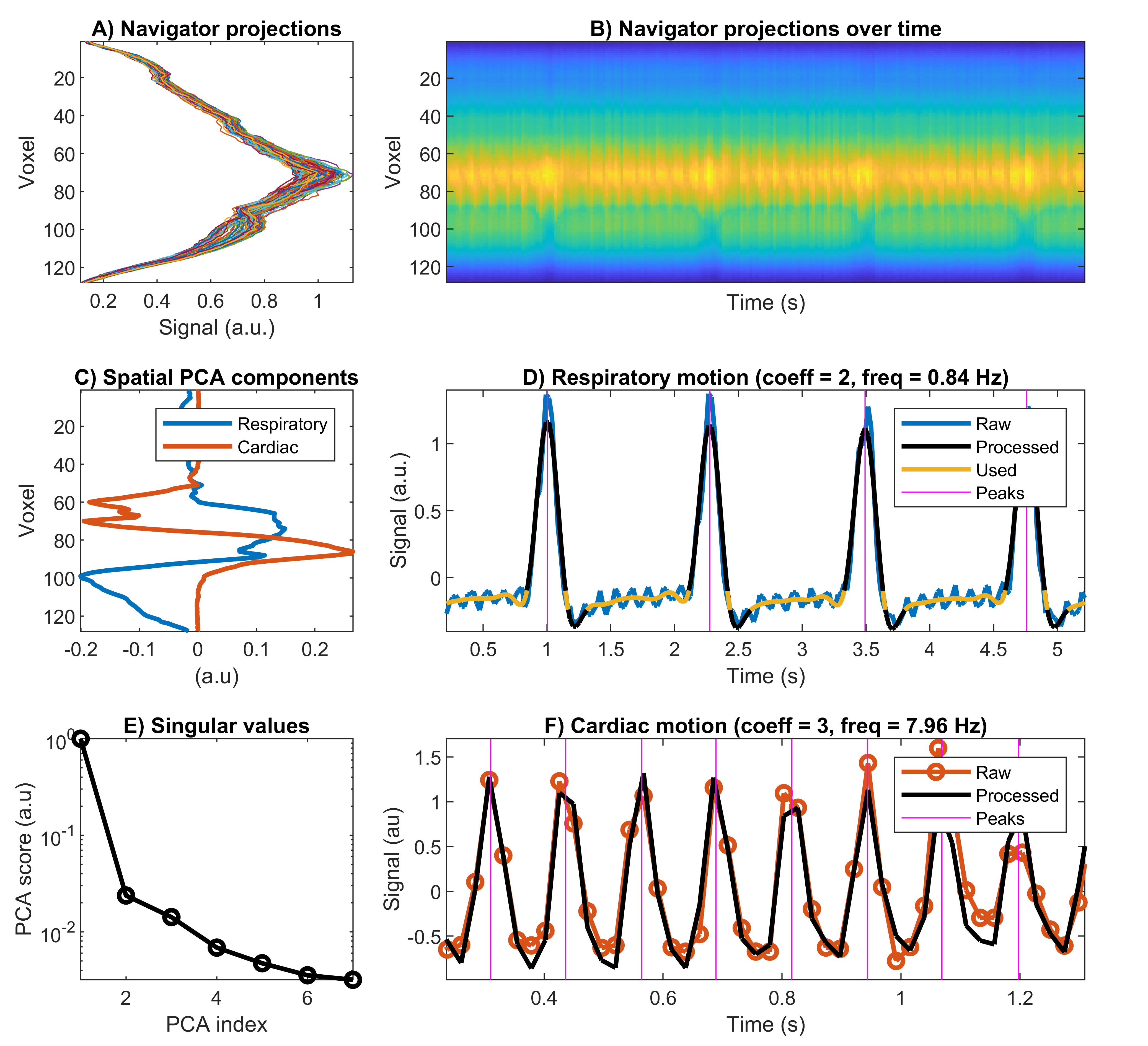}
    \caption{PCA-based motion sorting of the navigator data for subject \#01. A)~\&~B) Navigator magnitude projections over 5 s acquisition interval. C) Spatial principal components corresponding to cardiac and respiratory motion. D) Raw and processed temporal respiratory component, with data used for cardiac binning and detected respiratory peaks highlighted. Timing is matched to the panel B). E) First seven singular values demonstrating that significant portion of the information is contained within the first few principal components. F) Raw and processed temporal cardiac component, with detected cardiac peaks highlighted.}
    \label{fig:pca_plot}
\end{figure*}

All twelve mice were successfully imaged and the motion was resolved automatically without tuning any sort-related parameters. Figure~\ref{fig:pca_plot} illustrates the motion extraction for the \#01 mouse.
Respiratory and cardiac motions were qualitatively visible in the magnitude projections over time (Fig.~\ref{fig:pca_plot}B) with the overall signal variation between projections being relatively low (Fig.~\ref{fig:pca_plot}A).
PCA successfully separated the respiratory and cardiac motions to two mostly distinct components.
The spatial principal components associated with cardiac and respiratory motion differed, suggesting that the two motions are encoded in a different section of the navigator projections (Fig.~\ref{fig:pca_plot}C).
However, in the respiratory raw temporal principal component high frequency oscillations matching the expected cardiac frequency were seen. The low-pass filtering eliminates these extra oscillations as the processed signal was smooth which better allowed the end-expiratory signal detection. (Fig.~\ref{fig:pca_plot}D)
Cardiac motion was better detected from a separate principal component (Fig.~\ref{fig:pca_plot}F).
The first singular value contains significant portion of the information in the data, corresponding approximately to the average projection, with the following components encoding the motion information and the singular values quickly approaching the noise floor (Fig.~\ref{fig:pca_plot}E).

Across the twelve mice, heart rates ranged overall from 6.8 Hz to 10.6 Hz or 410 to 638 beats per minute, with the average acquisition heart rate being $8.6\pm1.0$ Hz. 
Respiratory gating retained $68.45\pm3.0$\% of the acquired data for the cardiac image reconstruction yielding approximately $33.3\pm 1.6$ thousand spokes for each image indicating consistent motion extraction performance irrespective of the cardiac or respiratory frequency. 
The number of spokes discarded from the whole acquisition due to the bin-size-matching criterion varied more between subjects.
For subject \#03, 29.8\% of the ECG was masked and 4.18\% of the R-peaks were discarded due to low quality data, but for others the values were less than 7.9\% and 2.06\%, respectively.
On average, $4880\pm695$ heart cycles were included in the error analysis per animal.(Table~\ref{table: params})
\begin{table*}[]
\centering
\caption{Relevant acquisition statistics for the full acquisition for all 12 imaged mice. From left to right: average heart rate over the whole acquisition, percentage of the collected data used in the reconstruction due to the respiratory gating, the number of spokes for each image, the number of spokes discarded from the whole acquisition because of the bin-size-matching constraint, percentage of the ECG signal that was automatically masked because of low signal quality, the number of discarded ECG R-peaks due to the constraint that the R-peaks need to match navigator detected peaks, and the number of R-peaks included in the error analysis. The first row shows the mean and standard deviation over all subjects.}
\begin{tabular}{c|c c c c c c c}
Subject
& \makecell{Avg. \\heart rate}
& \makecell{Data\\used}
& \makecell{Spokes/\\image}
& \makecell{Spokes\\discarded}
& \makecell{ECG\\masked}
& \makecell{R-peaks\\discarded}
& \makecell{R-peaks\\analysed} \\
& (Hz) & (\%) & (k) & (k) & (\%) & (\%) & (\#)\\[0.5ex]
\hline\hline
All & $8.6\pm1.0$ & $68.5\pm3.0$ & $33.3\pm1.6$ & $6.3\pm4.0$ & $8.7\pm 10.7$ & $1.28\pm1.29$ & $4880\pm695$\\ [0.5ex]
\#01  & 8.2  & 63.9 & 30.9 & 7.5  & 0     & 0.48 & 4952 \\
\#02  & 8.5  & 70.8 & 34.6 & 5.2  & 0     & 0.27 & 5145 \\
\#03  & 9.2  & 69.3 & 33.4 & 9.4  & 29.8 & 4.18 & 3654 \\
\#04  & 8.1  & 68.2 & 33.4 & 3.5  & 2.2  & 1.01 & 4754 \\
\#05  & 10.3 & 69.2 & 33.6 & 6.9  & 4.2  & 2.06 & 5791 \\
\#06  & 10.0 & 70.7 & 34.9 & 1.2  & 7.3  & 0.69 & 5587 \\
\#07  & 8.9  & 66.6 & 32.6 & 3.6  & 7.9  & 0.60 & 4947 \\
\#08  & 7.1  & 72.8 & 34.9 & 12.9 & 0.8  & 0.98 & 4211\\
\#09  & 8.9  & 70.2 & 34.5 & 2.5  &       &      & \\
\#10 & 7.6  & 62.4 & 29.7 & 13.5 &       &      & \\
\#11 & 8.4  & 67.4 & 32.9 & 6.0  &       &      & \\
\#12 & 7.5  & 70.1 & 34.4 & 3.4  &       &      & \\
\end{tabular}
\label{table: params}
\end{table*}

\begin{figure*}[t]
    \centering
    \includegraphics[width=1\linewidth]{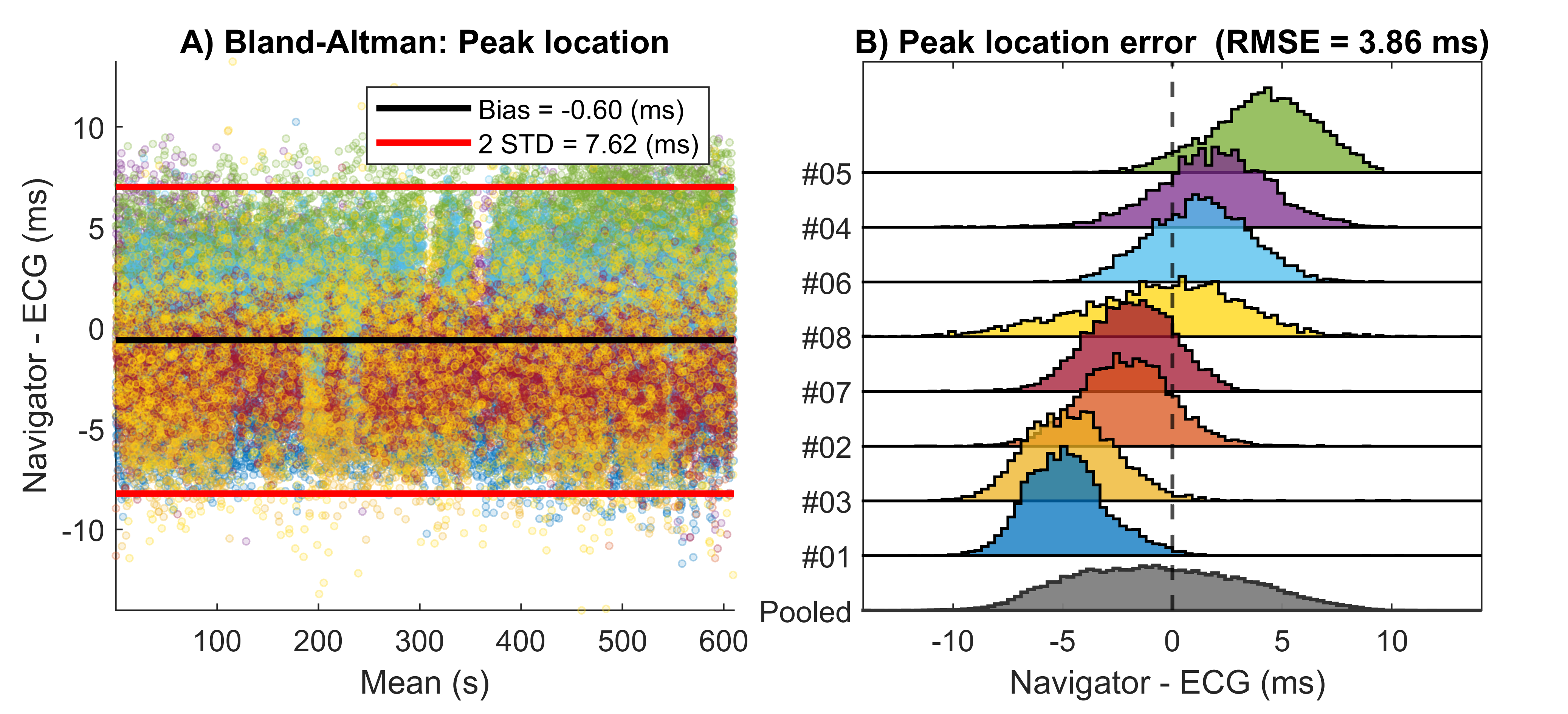}
    \caption{Peak timing differences between the navigator derived peaks and ECG estimated R-peaks. A) Bland-Altman of the peak timings showing minimal bias and low two standard deviation limits of agreement. B) Normalized histograms for each subject demonstrating that the timing error between the methods is subject-specific with some subjects trailing and some leading the ECG R-peaks. The pooled data bias is low. Rows have been sorted to aid visualization.}
    \label{fig:t_error}
\end{figure*}

Bland-Altman plot of the peak location demonstrates minimal -0.6 ms bias and 7.62 ms limits of agreement over all subjects. 
No significant variation within a subject as a function of acquisition time is observed. (Fig.~\ref{fig:t_error}A)
However, depending on the subject, the navigator estimated peak location can trail or lead the ECG R-peak (Fig.~\ref{fig:t_error}B). 

\begin{figure*}
    \centering
    \includegraphics[width=1\linewidth]{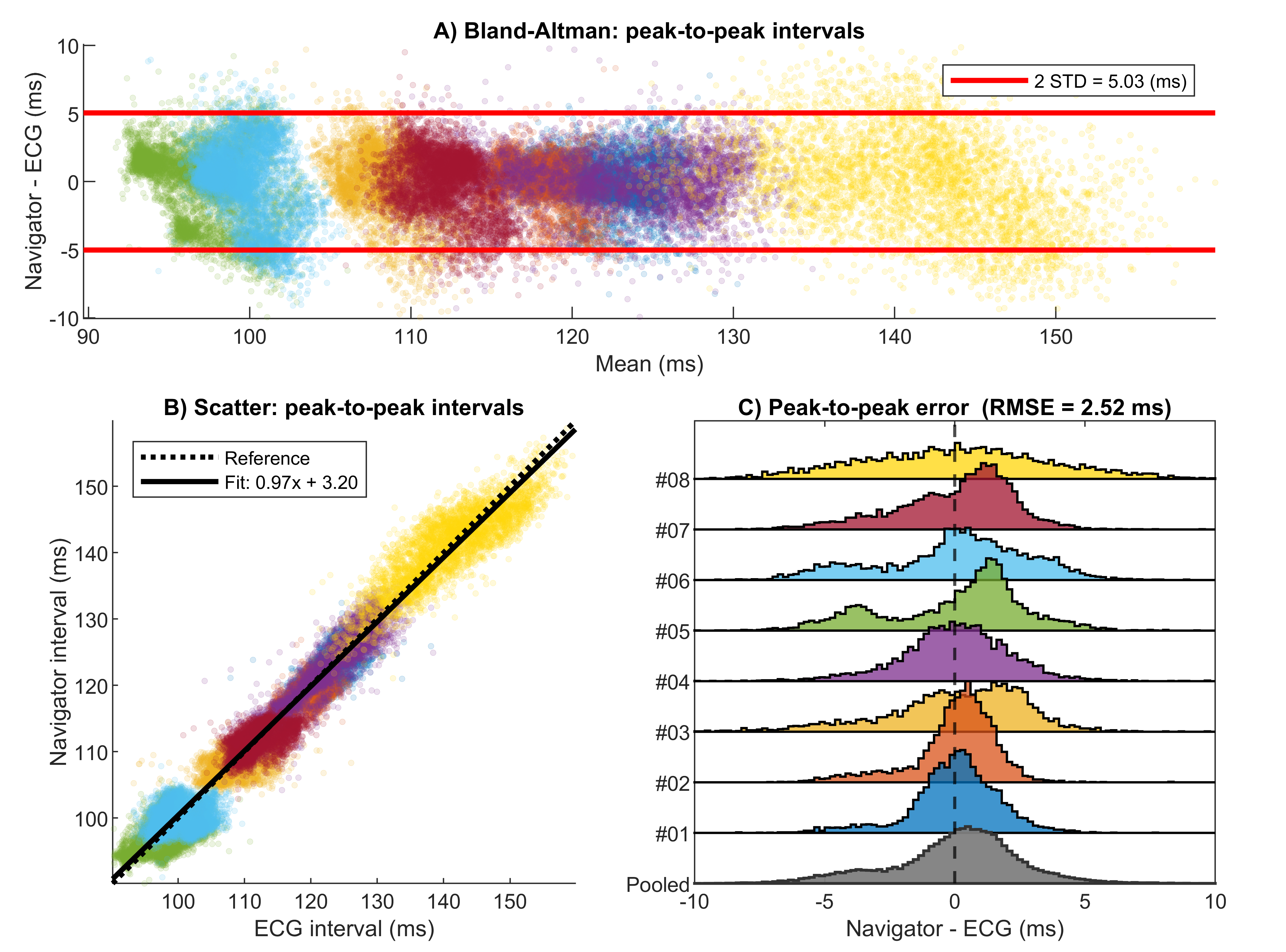}
    \caption{Peak-to-peak interval differences between the navigator derived and ECG estimated intervals. A) Bland-Altman plot demonstrating good agreement between the two measurements with low, two standard deviation, limits of agreement. Bias is not shown, since for error between estimated intervals it is close to zero by definition. B) Scatter plot showing navigator estimated intervals as a function of ECG estimated intervals. Linear correlation between the two methods is seen with as the trend line is $0.97x+3.20$. The coefficient of determination was $R^2=0.97$. C) The error between the estimated intervals visualized with histograms demonstrating that for some subjects, two-tailed histograms appear indicating some slight systematic differences between the two methods}
    \label{fig:p2p_error}
\end{figure*}

Despite the variation in the peak location, the navigator-estimated heart cycles consistently match the heart cycles estimated from the ECG R-peaks. The differences between the cycles estimated from the navigator and ECG signals stays relatively consistent for all observed heart rates. (Figure~\ref{fig:p2p_error}A) The calculated bias is not shown in the Bland-Altman plot as, by definition, it would always be approximately zero (Fig.~\ref{fig:p2p_error}A). Subjects \#03, \#05, \#06, and \#07, which had the highest observed heart rates (Table~\ref{table: params}), demonstrate two-tailed interval error histograms indicating that some systematic inaccuracies are present between the two methods (Figure~\ref{fig:p2p_error}C). Scatter plot of the navigator and ECG estimated intervals confirms the Bland-Altman findings with trend line fit of $0.97x + 3.20$ (Fig.~\ref{fig:p2p_error}B). The coefficient of determination was $R^2=0.97$.

\begin{figure*}
    \centering
    \includegraphics[width=0.95\linewidth]{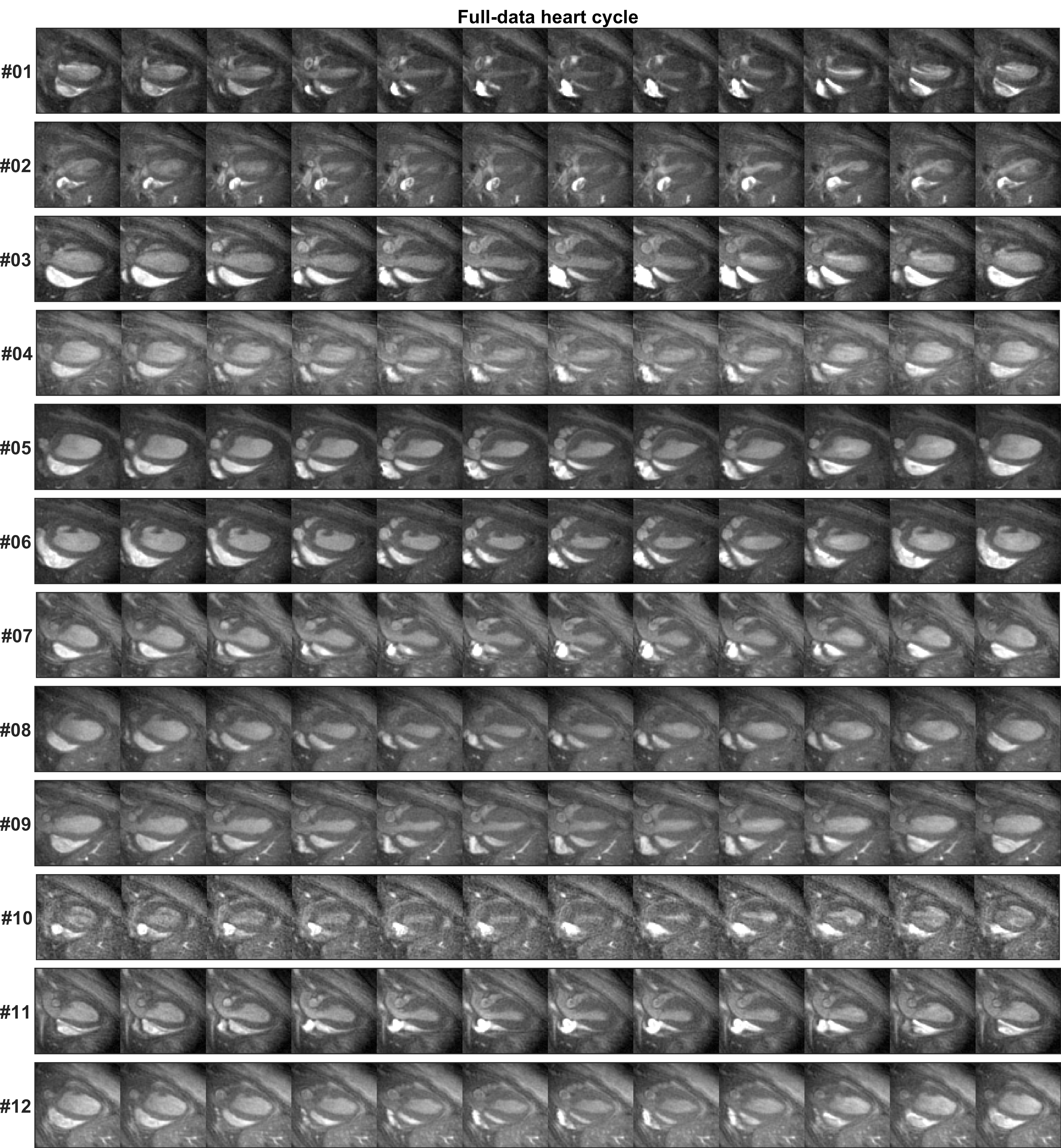}
    \caption{Retrospectively resolved cardiac cycles of all twelve mice, reconstructed from the full data with four iterations of preconditioned LSMR. A single slice is shown from the 3-D image. Subjects \#09 and \#10 were circularly shifted by six phases for display (Section~\ref{sec:image_recon}).}
    \label{fig:im_plot_lsmr}
\end{figure*}

\begin{figure*}
    \centering
    \includegraphics[width=0.95\linewidth]{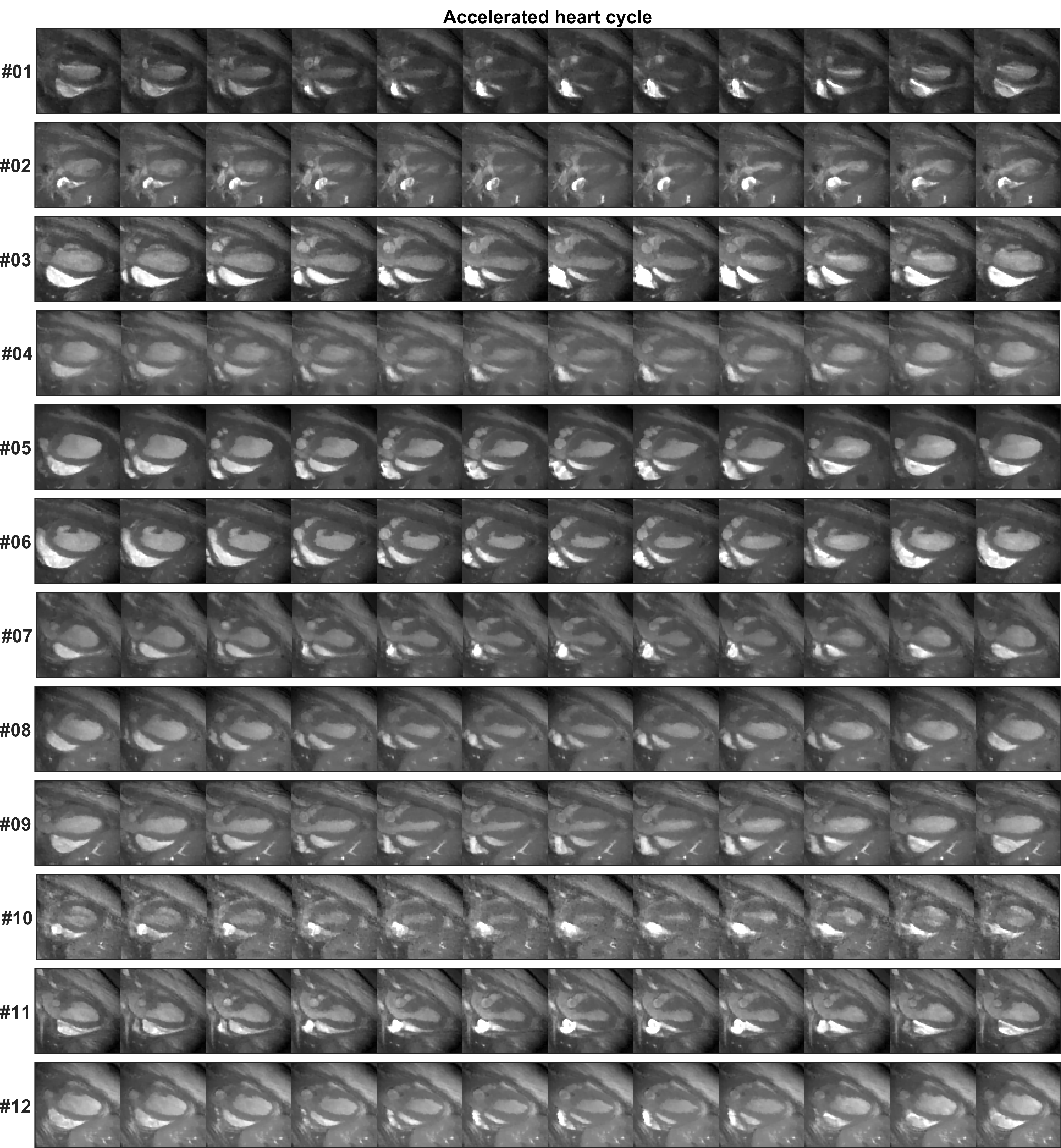}
    \caption{Retrospectively resolved cardiac cycles of all twelve mice, reconstructed from twofold retrospectively undersampled data with spatiotemporal total-variation-regularized ADMM. The same single slice is shown as in Figure~\ref{fig:im_plot_lsmr}.}
    \label{fig:im_plot_admm}
\end{figure*}

The retrospectively resolved cardiac cycles showed the expected transition from diastole to systole in all mice (Fig.~\ref{fig:im_plot_lsmr}). 
In all series, the first cardiac phase corresponded to either end-diastole or end-systole, consistent with the cardiac component tracking ventricular volume changes.
In the eight mice with ECG and the sign selection, the image series began at approximately end-diastole. 
Of the four mice without usable ECG, two (\#09 and \#10) series began at end-systole and were shifted for display. 
Visual assessment suggested that differences in heart size, heart rate, and image contrast between mice did not compromise cardiac phase resolution. 
Minor aliasing artifacts were visible, likely because the field of view was slightly smaller than the region excited by the surface coil. 
With twofold retrospective acceleration and CS reconstruction, image quality was visually comparable to that of the full-data reconstructions, with reduced noise and artifacts (Fig.~\ref{fig:im_plot_admm}).

The left ventricular EDV, ESV and EF were similar between the full-data and the accelerated reconstructions (Table~\ref{table:ed_es_ef}). Subject-to-subject variation in the functional parameters is large. For example, for subjects \#01 and \#10 the EDVs are 30.8 $\mu$l and 76.6 $\mu$l, respectively, denoting a almost 2.5 times volume difference. Still, despite the variation, and based on the other results, the motion extraction performed well for all subjects.
\begin{table*}[]
    \centering
    \caption{Left ventricular end-diastolic volume (EDV), end-systolic volume (ESV) and ejection fraction (EF) for the all-data and accelerated reconstructions. For the accelerated data, the value within the parentheses denotes the difference to the all-data value. The difference is calculated for the exact values and then rounded for presentation.}
    \begin{tabular}{c|c c c|c c c}
       \multicolumn{1}{c}{} & \multicolumn{3}{c}{All data} & \multicolumn{3}{c}{Accelerated data} \\
       Subject & EDV ($\mu$l) & ESV ($\mu$l) & EF (\%) & EDV ($\mu$l) & ESV ($\mu$l) & EF (\%)  \\[0.5ex]
       \hline\hline
        All & $49.4\pm16.1$ & $15.5\pm7.4$ & $70.2\pm6.6$ & $48.6\pm16.0$ & $15.6\pm7.9$ & $69.6\pm7.6$ \\[0.5ex]
        \#01 & 30.8 & 05.5 & 82.1    & 29.8 ($-1.0$) & 05.4 ($-0.1$) & 82.0 ($-0.1$) \\  % 636
        \#02 & 32.2 & 06.6 & 79.4    & 31.9 ($-0.3$) & 06.3 ($-0.3$) & 80.1 ($+0.7$) \\  % 637
        \#03 & 68.0 & 23.4 & 65.6    & 68.1 ($+0.1$) & 22.1 ($-1.3$) & 67.5 ($+1.9$) \\  % 643
        \#04 & 52.4 & 16.0 & 69.4    & 51.0 ($-1.4$) & 15.9 ($-0.1$) & 68.7 ($-0.6$) \\  % 644
        \#05 & 76.6 & 28.0 & 63.5    & 73.8 ($-2.8$) & 31.3 ($+3.3$) & 57.5 ($-5.9$) \\  % 649
        \#06 & 69.8 & 24.6 & 64.8    & 70.1 ($+0.3$) & 24.4 ($-0.2$) & 65.2 ($+0.4$) \\  % 650
        \#07 & 41.0 & 14.3 & 65.1    & 42.2 ($+1.2$) & 16.0 ($+1.7$) & 62.1 ($-3.0$) \\  % 652
        \#08 & 59.7 & 18.5 & 69.0    & 56.7 ($-3.1$) & 17.7 ($-0.8$) & 68.7 ($-0.3$) \\  % 645
        \#09 & 43.0 & 12.2 & 71.6    & 41.6 ($-1.4$) & 11.4 ($-0.9$) & 72.7 ($+1.1$) \\  % 642
        \#10 & 28.2 & 05.6 & 80.0    & 26.0 ($-2.2$) & 05.4 ($-0.3$) & 79.3 ($-0.6$) \\  % 648
        \#11 & 42.5 & 14.8 & 65.3    & 42.3 ($-0.3$) & 15.3 ($+0.6$) & 63.7 ($-1.6$) \\  % 653
        \#12 & 48.9 & 16.2 & 66.8    & 50.1 ($+1.2$) & 16.2 ($-0.1$) & 67.7 ($+0.9$) \\  % 647
    \end{tabular}
    \label{table:ed_es_ef}
\end{table*}

\section{Discussion}
Self-gated, free-running, isotropic 3-D cardiac MRI was feasible in all 12 mice, with quantitative comparison against ECG possible in eight as others had inadequate ECG signal quality. Cardiac and respiratory motions could be estimated with the PCA, and navigator-derived cardiac peak-to-peak intervals agreed closely with the ECG reference. Twofold retrospective undersampling combined with CS reconstruction produced similar, physiologically plausible \cite{zacchigna2021_standardizationechocardiographyevaluation}, EDV, ESV and EF values and images comparable to the full-data reconstructions from half of the acquired data. With the proposed method, the imaging setup did not require complex view planning and respiratory monitoring remained the only necessary external sensor for anesthesia management. All mice were processed with the same code which required no subject-specific parameter tuning.

Navigator-derived peak-to-peak intervals agreed closely with the ECG reference, supporting the use of the navigator signal for estimating cardiac cycle duration. The peak location RMSE of 3.86~ms and Bland-Altman bias of -0.6 ms indicates that the two signals did not identify precisely the same point within the cycle. It could reflect a difference between electrical activation and the peak of the navigator-derived motion component, an acquisition synchronization offset, or both. However, as the peak-to-peak intervals were accurately estimated with RMSE of 2.52~ms, the systematic error in peak location does not seem to play a significant role in the motion extraction.

The implemented framework for retrospective motion estimation is inspired by the best-among-those-tested PCA-approach of \cite{disopra2019_automatedapproachfully}. However, the cardiac motion is more sparsely sampled here, due to the high heart rate of mice, necessitating the proposed temporal component filtering steps. For peak location estimation, we also use peak location refinement \cite{prager2020_WirelessSubnanosecondRF} instead of Whitaker-Shannon interpolation, but most likely the difference in peak location between the two methods is small.

As only a single respiratory state was of interest, a simple retrospective respiratory gating was used during the motion sorting which retained on average $68.5\pm3.0$\% of the data, matching previous studious \cite{motaal2015_Functionalimagingmurine}. Multiple respiratory states could be resolved, by extending the motion binning to also account for the respiratory motion \cite{pang2014_ECGnavigatorfreefourdimensional, feng2018_5Dwholeheartsparse, disopra2019_automatedapproachfully} and advanced motion correction and reconstruction methods could be used to make use of the here discarded data \cite{ferincz2026_Automaticrespiratorybulk,ding2026_FreeRunningSimultaneousImaging,arshad2026_EMOReMotionRobust5D}.

3-D self-gated cardiac imaging of mice has been performed with similar spatial resolution but with approximately two hour acquisition times \cite{nieman2009_ThreedimensionalvivoMRIa}. Alternatively, self-gated multi-slice 2-D imaging with the ultra-short echo time sequence \cite{robson2003_MagneticResonanceIntroduction} and 1 mm slice thickness has been performed in 18 min 55 sec -- 1 min 30 sec with CS reconstruction and comparable spatial resolution \cite{motaal2015_Functionalimagingmurine} and in 45 min 45 sec with 0.13 mm spatial resolution \cite{hoerr2013_Cardiacrespiratoryselfgatedcine}. The present method provided full anatomical coverage with a nominal isotropic resolution of 0.195 mm within 13 minutes without the need for complex setup and view-planning. A clear benefit of the simple setup is that a greater proportion of the available anesthesia time can be devoted to imaging. 

Additionally, self-gated free-running 3-D acquisitions commonly use receiver coil arrays \cite{disopra2019_automatedapproachfully, pang2014_ECGnavigatorfreefourdimensional}, whose differing spatial sensitivities provide additional information for the PCA-based motion extraction. Here, successful motion extraction was demonstrated with a single surface coil allowing the use of this method with preclinical magnets, where commonly only one receiver coil is available.
The navigator estimated cardiac motion was assumed to depend on the contrast difference between the fresh unsaturated inflowing blood and the steady-state saturated tissues within the FOV and thus, to track some combination of the ventricular and atrial volume changes. To observe the the motion of the heart, high enough flip angle, to introduce $T_1$ contrast between the heart muscle and blood, and a local transmit coil, to retain the inflow contrast, are most likely required.

A previous study has shown that a navigator sampling frequency of four times the heart rate yields sufficient accuracy for cardiac cycle estimation in humans \cite{pang2014_ECGnavigatorfreefourdimensional}. The navigator sampling frequency of this study varied between 4--6.2 times the heart rate depending on the subject. Based on assessment of qualitative image series, all cardiac motions were accurately resolved, indicating that the navigator sampling frequency was adequate. However, the non-symmetric peak-to-peak error histograms of subjects with a higher heart rate, approximately 9-10 Hz, possibly indicate that higher navigator frequency could be beneficial. Although, the non-symmetric histograms could also be a result of the band-pass filtering of the cardiac component. 

If the relatively low navigator frequency proves to be inadequate, changing the MB-SWIFT with its gapped acquisition to the ZTE sequence \cite{weiger2012_MRIZeroEcho} would almost halve the repetition time, allowing higher navigator sampling frequency with the same spiral phyllotaxis trajectory, or alternatively longer phyllotaxis intervals. The latter would possibly provide better k-space coverage thus improving the image quality. The downside is that ZTE requires higher peak RF power for the same flip angle compared to MB-SWIFT \cite{idiyatullin2015_MultiBandSWIFT}.

The length of a single interleave in the spiral phyllotaxis trajectory is determined by the wanted navigator sampling frequency. The number of interleaves can be chosen flexibly with Fibonacci numbers producing interleaves with minimal trajectory jumps \cite{piccini2011_Spiralphyllotaxisnatural}. Here, the number of interleaves was chosen as a Fibonacci number which yields the total number of spokes, 59432, close to the number of spokes required by Nyquist, $128^2\pi = 51472$, for the chosen image resolution \cite{ljungberg2022_Motioncorrectedsilent}. The segmented ordering of the phyllotaxis trajectory was introduced \emph{only} to enable gradient artifact template estimation for the ECG. Without the need for ECG validation, the trajectory could be repeated sequentially and, hardware permitting, acquired continuously, simplifying the motion extraction.

The isotropic non-Cartesian acquisition allowed retrospective reconstruction in any desired orientation by rotating the k-space prior to reconstruction, a method which was successfully leveraged in this study to better align the long axis of the heart with a image array plane for better visualization. Isotropic data could be re-sliced in any orientation but by performing the rotation prior to the reconstruction, explicit image domain interpolation is not necessary. Further, by leveraging the isotropic resolution and k-space rotations it could be possible to accurately estimate the volumes and functional parameters for all four chambers of the heart, but such an endeavor is beyond the scope of this article.

The retrospective CS acceleration indicates that a 6 minute acquisition could also be feasible. Manual tuning of the regularization parameters was done once, and the same values could be used for each mice, indicating that a similar set-and-forget approach could work for even larger set of mice and allow for prospective acceleration. 

The image reconstruction framework was an in-house implementation, which allowed for CPU or GPU computations. The computation times were approximately minutes for GPU (Nvidia RTX PRO 4000 Blackwell) and minutes to hours on the CPU (2x Intel Xeon Gold 5220R) on a shared computational server. Computation times are expected to vary significantly depending on the implementation and hardware available.

Minor aliasing artifacts, likely caused by a field of view slightly smaller than the region excited by the surface coil, were visible. The aliasing most likely affects the navigator, but the cardiac motion of all mice could still be successfully resolved. 
ECG validation was limited by residual artifacts and noise, which allowed reliable R-peak detection in eight of twelve mice. Moreover, navigator information informed ECG peak detection, peak matching, and component sign selection, so the ECG reference was not fully independent. The matching window (0.1 times the median interval, approximately 9.6~ms -- 14.18 ms for all subjects) may also have bounded the peak location errors entering the analysis and thereby narrowed the limits of agreement. Although only $1.28\pm1.29$\% of the detected R-peaks were excluded. 
Only healthy, young adult mice under isoflurane anesthesia were studied, and the cardiac component was selected within a 6--12 Hz window that may require adjustment for other heart rates. 
Surface-coil sensitivity, coil positioning, flip angle calibration, and FOV most likely influence the the navigator signal but such effects were not studied here. Some image contrast variation can be seen between subjects, presumably due to flip angle calibration differences,  (\ref{fig:im_plot_lsmr} \& \ref{fig:im_plot_admm}), but all acquisitions were succesfully resolved, thus the method seems somewhat robust.
The respiratory signal was not validated against an independent reference, but a respiratory cycle resolved image series (not shown) qualitatively confirmed that the motion was indeed breathing. 
The PCA sign ambiguity, which is present without the ECG reference, means that the resolved image series can begin from approximately end-diastole or end-systole. An effect which needs to be manually account for depending on the wanted end result.
As the left ventricular EDV, ESV, and EF values were only used to confirm that the acceleration does not significantly affect the analysis of cardiac motion, no validation against other measurements were performed. The estimated values are, however, physically plausible \cite{zacchigna2021_standardizationechocardiographyevaluation}. 
The actual image resolution is most likely lower than the nominal voxel size due to the undersampled acquisition, but the exact image resolution is hard to quantify. The CS reconstruction also effects the resolution for the accelerated images. Conversely, by acquiring more data, the true image resolution is expected to increase until it reaches the nominal voxel size.

\section{Conclusions}
The present findings demonstrate the feasibility of free-running, self-gated, zero-echo-time, isotropic 3-D cardiac MRI in mice and provide quantitative support for navigator-derived cardiac timing. 

\section{Acknowledgements}
This work was supported by the Research Council of Finland (Flagship of Advanced Mathematics for Sensing Imaging and Modelling grant 358944; grant 354693; grant 325146), the Finnish Foundation for Cardiovascular Research, and State Research Funding for university-level health research, Kuopio University Hospital, Wellbeing Service County of North Savo. Part of the work was carried out with the support of Kuopio Biomedical Imaging Unit, University of Eastern Finland, Kuopio, Finland (part of Biocenter Kuopio, Finnish Biomedical Imaging Node, and EuroBioImaging).

\printbibliography

\end{document}